\documentclass[aps,pra,reprint,superscriptaddress,nofootinbib,longbibliography]{revtex4-2}
\usepackage[T1]{fontenc}
\usepackage{amsmath,amssymb,mathtools,bm,braket,graphicx}
\usepackage{booktabs}
\usepackage{siunitx}
\usepackage{xcolor}
\usepackage[colorlinks=true,citecolor=blue,linkcolor=magenta]{hyperref}
\newcommand{\Tr}{\operatorname{Tr}}
\newcommand{\cH}{\mathcal H}

\newcommand{\id}{\mathbb I}

\begin{document}
\title{Coherent-core simulation for quantum dynamics}

\author{Pablo Bermejo}
\affiliation{Donostia International Physics Center, Paseo Manuel de Lardizabal 4, E-20018 San Sebasti\'an, Spain}
\affiliation{Department of Applied Physics, University of the Basque
Country (UPV/EHU), 20018 San Sebastián, Spain}

\author{M. Cerezo}
\thanks{cerezo@lanl.gov}
\affiliation{Information Sciences, Los Alamos National Laboratory, Los Alamos, NM 87545, USA}

\begin{abstract}
The correlations generated during the evolution of a quantum system need not be equally important for all quantities of physical interest. Motivated by this observation, we introduce a general framework for simulating quantum dynamics called coherent-core simulation (CCS). In CCS, we exploit the structure of the evolution, possibly through a change of representation, to identify a subsystem, the coherent core, within which we retain the quantum dynamics. The rest of the system is treated as an environment whose influence on the core is described at a lower computational cost.  In particular, we discuss how to couple the coherent core to effective fields, stochastic trajectories, and compressed quantum states, and how to account for additional quantum correlations by combining simulations on different coherent subsystems. CCS thus allows us to tailor the simulation of quantum dynamics to the physical quantities we wish to calculate.
\end{abstract}
\maketitle

\textit{Introduction.---} Classically predicting a physical property of a quantum system after a dynamical process does not always require keeping track of its full wavefunction. Indeed, the correlations that make the representation of a quantum state computationally challenging need not all be relevant to the quantity one wishes to compute. While traditional tensor-network methods exploit the structure of quantum correlations to construct compressed representations of quantum states~\cite{white1992density,Vidal2003Efficient,schollwock2011density,orus2014practical,cirac2020matrix}, other approaches focus directly on the information required to compute selected physical quantities. These include, for instance,  observable-oriented tensor-network methods~\cite{markov2008simulating,white2018quantum,rakovszky2022dissipation}, Pauli propagation~\cite{rall2019simulation,angrisani2024classically,rudolph2023classical,rudolph2025pauli,perez2026state}, Lie-algebraic simulation methods~\cite{somma2006efficient,goh2023lie,barligea2026enabling,chang2026practical,anschuetz2022efficient}, and influence-functional approaches~\cite{feynman2000theory,banuls2009matrix,strathearn2018efficient,jorgensen2019exploiting,lerose2021influence,carignano2024temporal,vilkoviskiy2026temporal}.

A natural consequence of this observation is that different parts of a quantum system may warrant different levels of approximation. This idea is closely related to the physical intuition behind mean-field theory, where the influence of one part of the system on another is approximated by an effective field. More sophisticated approaches, such as dynamical mean-field theory and density matrix embedding theory, retain quantum correlations within a subsystem coupled to an effective quantum environment~\cite{georges1996dynamical,kotliar2001cellular,knizia2012density,kretchmer2018real}. Related ideas underlie methods that couple quantum clusters to classical, semiclassical, or quantum environments~\cite{starkov2018hybrid,starkov2020free,wurtz2018cluster,braemer2024cluster,nagao2025two}.

Building on these observations, we introduce a general framework for simulating quantum dynamics which we call \emph{coherent-core simulation} (CCS). Given a quantity of physical interest, we examine how it arises from the interactions between different degrees of freedom during the evolution. This guides our construction of a subsystem, the coherent core, whose joint quantum dynamics we retain, and our choice of how to account for the influence of the remaining degrees of freedom. We further develop a procedure for incorporating the effects of neglected correlations by combining calculations on different coherent subsystems. The goal of this Letter is to present the general formalism of CCS (also schematically shown in Fig.~\ref{fig:ccs-schematic}) and illustrate its main ideas through a simple physical example. In the appendix, we discuss how existing simulation methods fit within the CCS framework and how their techniques can be combined in a CCS calculation. More importantly, we refer the reader to our companion paper~\cite{bermejo2026otoc} for a large-scale application of CCS and an assessment of its computational performance.

\begin{figure*}[t]
    \centering
    \includegraphics[width=1\linewidth]{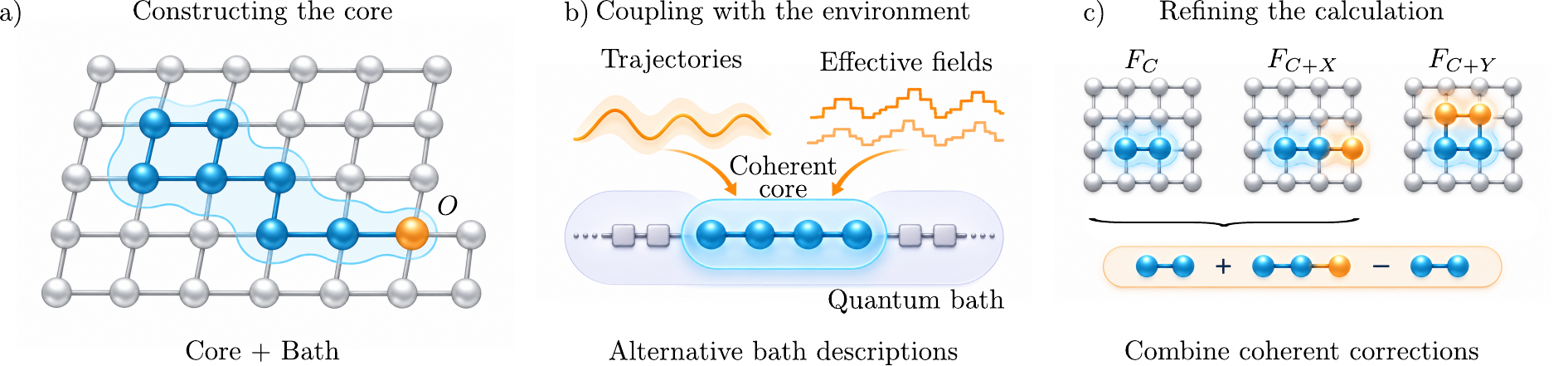}
\caption{Schematic representation of coherent-core simulation (CCS). (a) Given a quantity of interest, here the expectation value of an observable $O$, we choose a representation of the dynamics and partition the system into a coherent core (blue) and its environment (gray). (b) The quantum dynamics within the core is retained, while the influence of its environment is accounted for through effective fields, stochastic trajectories, compressed quantum states, or combinations thereof. (c) The calculation of a quantity $F$ can be refined by improving the description of the bath, enlarging the core, or combining predictions obtained with different coherent cores. Here we illustrate the latter by separately incorporating two bath regions $X$ and $Y$ (orange) into the core and constructing the corrected prediction.}
\label{fig:ccs-schematic}
\end{figure*}

\textit{Constructing the coherent core.---}
Let $\mathcal U$ be a set of elementary unitaries describing the dynamics of a quantum system prepared in an initial state $\rho_0$. We are interested in computing quantities of the form
\begin{equation}
    F=\Tr[OK\rho_0 L^\dagger],
    \label{eq:general_target}
\end{equation}
where $O$ is an operator and $K$ and $L$ are ordered products of elements of $\mathcal U$, their inverses, and operator insertions. This expression encompasses expectation values as well as time-ordered and out-of-time-ordered correlation functions. For ease of presentation, we introduce CCS for the expectation value of an observable $O$ after $T$ steps,
\begin{equation}
    F(T)=\Tr[O U_T\rho_0 U_T^\dagger],
    \label{eq:target}
\end{equation}
where $U_t=u_t\cdots u_1$, with $u_j\in\mathcal U$. The transformation of general correlation functions of the form in Eq.~\eqref{eq:general_target} is discussed in Appendix~\ref{app:frames}.

The first step of CCS is to find a representation of the dynamics and a subsystem within which the quantum correlations most relevant to the quantity of interest can be retained. These two choices are closely related, as a change of representation may allow us to construct a smaller coherent core or simplify its interactions with the environment. We implement such a change of representation by decomposing the elementary unitaries as
\begin{equation}
    u_t=w_t e^{-ih_t},
\end{equation}
where $w_t$ is the unitary whose action we absorb into the change of representation and $h_t$ is the Hermitian generator of the remaining dynamics. Defining $G_t=w_t\cdots w_1$, with $G_0=\id$, we can write
\begin{equation}
    U_t=G_tV_t,\qquad
    V_t=e^{-i\widetilde h_t}\cdots e^{-i\widetilde h_1},
    \label{eq:frame}
\end{equation}
where
\begin{equation}
    \widetilde h_t=G_{t-1}^\dagger h_tG_{t-1}.
    \label{eq:interaction-picture}
\end{equation}
We can thus calculate Eq.~\eqref{eq:target} by evolving $\rho_0$ under the transformed generators $\widetilde h_t$ and measuring the transformed observable $\widetilde O=G_T^\dagger OG_T$. In choosing the $w_t$, we must balance the simplification of the dynamics against the cost of constructing the frame, representing the transformed generators and evaluating the transformed observable and any operator insertions. If the original representation is already well suited to the construction of the core, we simply choose $w_t=\id$.

More interesting choices of $w_t$ arise when parts of the dynamics admit an efficient classical description. For instance, in circuits containing SWAP gates, we can absorb these gates into the change of representation by keeping track of the permutations of the qubits, such that the remaining interactions act on an emergent connectivity graph, as illustrated in our companion paper~\cite{bermejo2026otoc}. Similarly, in interacting fermionic systems, we can absorb the evolution generated by the quadratic part of the Hamiltonian into a time-dependent transformation of the fermionic modes, leaving the  interactions to generate correlations beyond the Gaussian description. In both cases, the change of representation introduces no approximation but can make it easier to identify which quantum correlations are relevant to the quantity of interest.

Let $C$ denote the coherent core in the chosen representation and $B$ the remaining degrees of freedom, which we refer to as the bath, with $\cH=\cH_C\otimes\cH_B$. For a given core, we decompose the transformed generators as
\begin{equation}
    \widetilde h_t=h_{C,t}+h_{B,t}+h_{CB,t},
    \label{eq:partition}
\end{equation}
where $h_{C,t}$ and $h_{B,t}$ act exclusively on the core and bath, respectively. The interactions between them can be written without loss of generality as
\begin{equation}
    h_{CB,t}=\sum_\mu g_{t,\mu}A_{t,\mu}\otimes B_{t,\mu},
    \label{eq:couplings}
\end{equation}
where $g_{t,\mu}$ are real coefficients and $A_{t,\mu}$ and $B_{t,\mu}$ are Hermitian operators acting on the core and bath, respectively. The crucial simplification in CCS is that we retain the quantum dynamics within the core while describing the dynamics of the bath and the correlations generated between the core and bath at a lower computational cost.

To illustrate these ideas, consider a chain of interacting qubits in which a local perturbation is applied to the initial state $\rho_0$ and its effect is measured at a different site after a period of Hamiltonian evolution. A natural choice of core would include the qubits connecting the perturbation and measurement sites, possibly extending beyond them, while treating the rest of the chain as its environment. The aim is then to reproduce the propagation of the perturbation within the core while accounting for the influence of the surrounding qubits at a reduced computational cost. Indeed, we study this problem numerically below.

\textit{Coupling the core to its environment.---} Having determined the core-bath partition, we now discuss how different descriptions of the bath can be obtained by exploiting the structure of the interactions in Eq.~\eqref{eq:couplings}. We illustrate this for individual interaction generators of the form $gA\otimes B$ and their associated gates $e^{-igA\otimes B}$. When the generators contain several noncommuting terms, such gates can be obtained through a suitable compilation or product-formula decomposition.

The simplest approximation is to describe the interactions between the core and bath through the fields that they exert on one another. Let $a$ and $b$ be the expectation values of $A$ and $B$ in reference states of the corresponding subsystems. We can write $A\otimes B=b A\otimes\id+a\id\otimes B-ab\id+(A-a\id)\otimes(B-b\id)$. The first three terms describe reciprocal fields and a scalar shift, while the last term couples fluctuations in the two subsystems. Since these terms commute, the corresponding gate can be factorized into local evolutions and a residual interaction. Neglecting the latter gives a cluster mean-field approximation, as in coupled quantum-cluster methods~\cite{starkov2020free}. The bath itself may be divided into smaller quantum clusters, with their mutual interactions treated in the same way. The fields can be obtained self-consistently by evolving the core and bath clusters and updating the fields from their respective states. Within each cluster, the quantum dynamics is retained.

One can go beyond the mean-field approximation by accounting for fluctuations in the fields exerted by the bath~\cite{grasser2021dynamic,grasser2023understanding}. For instance, one could consider a stochastic construction based on the spectral decomposition of the bath operators. For a boundary gate $e^{-igA\otimes B}$ with $B^2=\id$, we have
\begin{equation}
    e^{-igA\otimes B}=e^{-igA}\otimes P_B^+
    +e^{igA}\otimes P_B^-,
    \label{eq:conditional-gate}
\end{equation}
where $P_B^\pm=(\id\pm B)/2$. At each boundary gate, we sample $s=\pm1$ according to the state of the bath, project the bath onto the corresponding eigenspace, and apply $e^{-igsA}$ to the core. Between boundary gates, the bath evolves under its internal generators. The core thus evolves under fluctuating fields that can be correlated in time. As shown in Appendix~\ref{app:records}, for a single forward evolution this construction amounts to neglecting interference between different bath histories~\cite{feynman2000theory,lerose2021influence,griffiths1984consistent}. The cost of sampling these histories can be reduced further by partitioning the bath into smaller quantum clusters and approximating their mutual interactions.

Next, let us note that rather than approximating the interactions between the core and bath, one can also retain these interactions and approximate the correlations they generate. For instance, we can represent the joint state of the core and bath through a tensor network, distributing the computational resources unevenly across the network. In a matrix-product-state representation, this can be achieved by retaining all Schmidt coefficients across bonds within the core, or truncating them to a higher accuracy than those across bonds within the bath and at the core--bath boundaries. All gates in the evolution are applied, and the approximation enters through the compression of the state. The accuracy of the calculation can then be improved either by enlarging the coherent core or by increasing the bond dimension used to represent its environment. We illustrate this approach numerically below.

More generally, a quantum description of the bath need not explicitly retain its original degrees of freedom. One may instead introduce auxiliary quantum degrees of freedom to reproduce the influence of the bath on the core, as is done in dynamical mean-field theory. Finally, we note that when computing quantities involving multiple forward and backward evolutions as in Eq.~\eqref{eq:general_target}, the bath description must be used consistently throughout the calculation. For instance, in the stochastic construction, the same realization of the bath fields should be used when evaluating an evolution and its inverse, so as to preserve their cancellation in the absence of operator insertions. We discuss the calculation of such quantities, as well as the treatment of correlated initial states and observables involving bath operators, in Appendices~\ref{app:records} and \ref{app:frames}.

\textit{Improving the calculation.---} A CCS calculation can be refined by enlarging the coherent core or by improving the description of its environment, for instance by increasing the size of the bath clusters or the bond dimension of its tensor-network representation. One can also combine calculations performed with different choices of coherent core and bath to obtain a more accurate prediction.

As an example of the latter, let $F_C$ denote the prediction obtained with a given coherent core and bath description, and consider two regions $X$ and $Y$ of the bath. Rather than incorporating both regions into the core simultaneously, we can estimate their individual contributions to the quantity of interest by incorporating each region separately. This gives the corrected prediction
\begin{equation}
    F^{(1)}=F_C+(F_{C+X}-F_C)+(F_{C+Y}-F_C),
    \label{eq:first-correction}
\end{equation}
where $F_{C+X}$ and $F_{C+Y}$ are the predictions obtained with the corresponding enlarged cores. The additional contribution arising from treating both regions coherently is given by
\begin{equation}
    \Delta_{XY}=F_{C+X+Y}-F_{C+X}-F_{C+Y}+F_C.
    \label{eq:second-correction}
\end{equation}
More generally, given a partition of the bath into regions, we can associate a correction with each subset $S$ of these regions through the inclusion--exclusion formula
\begin{equation}
    \Delta_S=\sum_{A\subseteq S}(-1)^{|S|-|A|}F_{C+A},
    \label{eq:mobius}
\end{equation}
where $\Delta_\varnothing=F_C$. Retaining corrections involving up to $p$ regions gives
\begin{equation}
    F^{(p)}=\sum_{|S|\leq p}\Delta_S.
    \label{eq:correction-order}
\end{equation}
Indeed, including all subsets recovers the full-system calculation if the full coherent system is treated exactly. The advantage of this construction is that, when low-order corrections suffice, the effects of correlations involving many regions of the bath can be accounted for through a series of calculations on smaller coherent subsystems. Crucially, related constructions have been used in numerical linked-cluster methods~\cite{rigol2006numerical,mallayya2018quantum,wild2023classical}, cluster-correlation expansions~\cite{yang2008publisher,yang2009quantum}, and, more recently, in simulations of random quantum circuits based on local interference~\cite{suchsland2026local}. Here, the corrections are constructed relative to a reference calculation that already accounts, albeit approximately, for the influence of the entire bath.

\begin{figure*}
    \centering
    \includegraphics[width=1\linewidth]{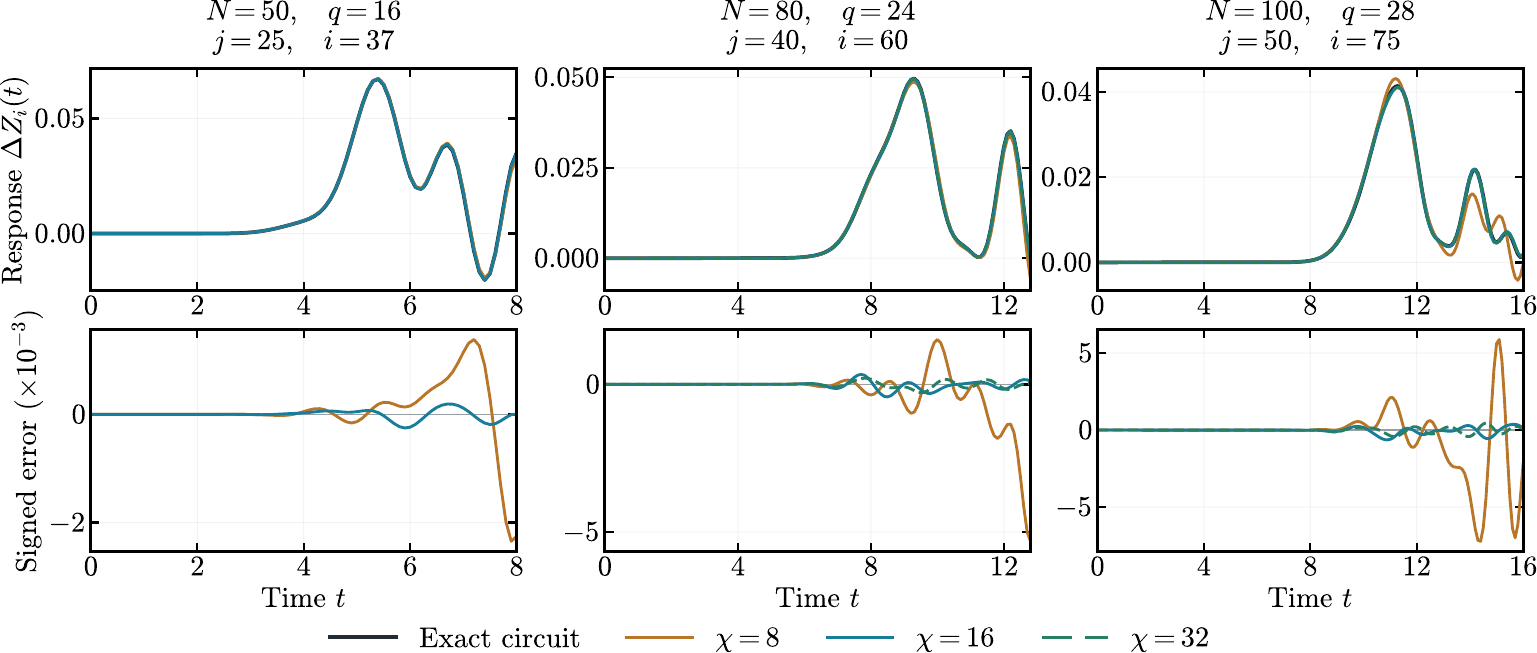}
\caption{Coherent-core simulation of the propagation of a local perturbation. The upper panels show the response $\Delta Z_i(t)$ for chains of $n=50$, $80$, and $100$ qubits, with coherent cores of $q=16$, $24$, and $28$ qubits, respectively. We compare the exact free-fermion simulation of the evolution circuit (black) with CCS calculations for different maximum bath Schmidt ranks $\chi$. The lower panels show the signed error $\Delta Z_i^{\rm CCS}(t)-\Delta Z_i^{\rm exact}(t)$. Increasing $\chi$ allows us to accurately reproduce the response as both the distance between the perturbation and measurement sites and the evolution time increase.}
\label{fig:ccs-response}
\end{figure*}

Another possibility arises when a simpler version of the dynamics can be simulated efficiently on the full system. Let $F_{\rm tract}$ denote the prediction for this simpler problem and $F_{\rm tract,C}$ its prediction obtained using the same coherent core and bath approximation as for $F_C$. We can then estimate the quantity of interest as
\begin{equation}
    F_{\rm CCS}=F_{\rm tract}+(F_C-F_{\rm tract,C}).
    \label{eq:subtraction}
\end{equation}
In this way, we use CCS to calculate the change in the physical quantity due to the additional interactions, rather than the quantity itself. This is the dynamical analogue of subtractive multilevel methods used in electronic structure~\cite{svensson1996oniom}, and can be combined with the corrections in Eq.~\eqref{eq:mobius}.

\textit{Illustration.---} To showcase the CCS framework, we return to the problem of computing the response of a quantum system to a local perturbation. We consider an open chain of $n$ qubits with Hamiltonian
\begin{equation}
    H=\sum_{k=1}^{n-1}(X_kX_{k+1}+0.5Y_kY_{k+1})
    +0.6\sum_{k=1}^{n}Z_k.
    \label{eq:xy-hamiltonian}
\end{equation}
Starting from a ground state of $H$ with definite parity, we apply a local rotation $B_j=\exp(-i\pi Z_j/4)$ at site $j=\lfloor n/2\rfloor+1$ and compute the response at site $i$,
\begin{align}
    \Delta Z_i(t)={}&
    \langle B_j^\dagger U^\dagger(t)Z_iU(t)B_j\rangle_0
    -\langle U^\dagger(t)Z_iU(t)\rangle_0,
    \label{eq:response}
\end{align}
where expectation values are taken with respect to the initial ground state. We implement the dynamics using a second-order product formula with time step $\delta t=0.05$, and $U(t)$ denotes the resulting discrete evolution circuit. We have deliberately chosen a Hamiltonian for which the dynamics can be simulated exactly using a free-fermion representation. This allows us to benchmark the approximation made in CCS independently of the errors associated with the product formula, and to do so for system sizes well beyond those accessible to statevector simulation. As such, we purposefully do not use the free-fermion structure when evolving the core and baths.

We construct the coherent core in the original qubit representation ($w_t=\id$), including every qubit along the path from the perturbation site $j$ to the measurement site $i$, as well as a few additional qubits on either side. The core is coupled to matrix-product-state representations of the left and right baths, with a maximum Schmidt rank $\chi$ across the bath bonds and the two core-bath boundaries. All gates in the evolution circuit are applied. Further details of the numerical implementation are given in Appendix~\ref{app:numerics}.

We first consider a chain of $n=50$ qubits and a measurement site $i=j+5$. We construct cores of $q=8$, $12$, and $16$ qubits by including one, three, and five additional qubits on each side of the source--measurement path, respectively. In these calculations, the core is represented by a single uncompressed tensor, and truncations are performed only within the bath and across the core--bath boundaries. Table~\ref{tab:ccs-convergence} reports the relative root-mean-square error in the response for different core sizes and bath ranks $\chi$, for evolution times up to $T=8$. The error is normalized by the root-mean-square exact response and accounts for both initial-state encoding and evolution errors. Increasing $\chi$ improves the accuracy for all core sizes considered, while enlarging the core reduces the error for $\chi=8$ and $16$. Interestingly, the error is not monotonic in the core size for $\chi=4$, illustrating the importance of adequately describing the environment when enlarging the core. For completeness, in Appendix~\ref{app:mps-comparison} we compare the accuracy and computational cost of CCS and conventional MPS methods in estimating the response in Eq.~\eqref{eq:response}.

\begin{table}[t]
    \centering
    \setlength{\tabcolsep}{12pt}
    \renewcommand{\arraystretch}{1.2}
    \begin{tabular}{
        c
        S[table-format=2.1]
        S[table-format=2.2]
        S[table-format=1.4]
    }
        \toprule
        & \multicolumn{3}{c}{Bath rank $\chi$} \\
        \cmidrule(lr){2-4}
        Core size $q$ & {4} & {8} & {16} \\
        \midrule
        8  & 49.9 & 24.7 & 0.255  \\
        12 & 26.8 & 9.99 & 0.116  \\
        16 & 35.4 & 3.36 & 0.0313 \\
        \bottomrule
    \end{tabular}
    \caption{Relative RMS error (\%) for different core sizes $q$ and bath ranks $\chi$. Here $n=50$, $i=j+5$, and $T=8$.}
    \label{tab:ccs-convergence}
\end{table}

We next consider the propagation of the perturbation over increasingly large distances. To this end, we take $i=\lfloor 3n/4\rfloor+1$ and $T=0.16n$, such that both the source-measurement separation and the evolution time grow approximately linearly with $n$. To accommodate larger cores, we also represent the core using a matrix product state. However, rather than imposing a maximum Schmidt rank on its internal bonds, we restrict the relative discarded squared Schmidt weight at each internal truncation to at most $10^{-8}$.

Figure~\ref{fig:ccs-response} shows the responses obtained for chains of $50$, $80$, and $100$ qubits, together with their deviations from the exact results. For $n=100$, a core of $28$ qubits coupled to a bath with $\chi=32$ reproduces the response at a distance of $25$ sites from the perturbation with a relative root-mean-square error of approximately $1\%$ up to $T=16$. Moreover, for all system sizes considered between $n=20$ and $100$, we find that bath ranks of $16$ or $32$ suffice to reproduce the responses at both $i=\lfloor 3n/4\rfloor+1$ and $i=j+5$ with a maximum absolute error below $10^{-3}$ over all sampled times. For comparison, at each sampled time these errors are smaller than one quarter of the standard error associated with estimating the response using $10^5$ ideal quantum measurements per branch.

\textit{Discussion.---}
The reader may be surprised by the simplicity of the formalism presented in this Letter. However, we regard this as a feature, not a bug. By not focusing on a particular representation of the dynamics, a criterion for selecting the coherent core, or a particular approximation to its environment, CCS can be adapted to a wide range of physical problems. Rather than attempting to anticipate all possible realizations of CCS, we prefer to let the simulations speak for themselves.

In our companion paper~\cite{bermejo2026otoc}, we apply CCS to the first- and second-order out-of-time-order correlators (OTOCs) measured in Google's Willow hardware  experiment~\cite{google2025observation}. There, we show how a change of representation combined with a stochastic description of the environment allows us to reproduce the experimentally observed fluctuations of OTOCs in regimes where conventional simulation methods struggle. For the original $40$-qubit benchmarks, CCS outperforms both the quantum processor and previously reported classical simulations in reproducing the reference correlators, while reducing the reported classical runtime for first-order OTOCs by a factor of approximately $3{,}000$. Moreover, using modest computational resources, we reproduce the experimentally measured fluctuations of second-order OTOCs on $65$ qubits, a regime for which a practical quantum advantage was claimed.

These results illustrate the distinction between the difficulty of representing a quantum state and that of calculating a physical property of that state. Even when the quantum correlations generated throughout the system make its wavefunction difficult to represent, a much simpler description of those correlations may suffice to reproduce the quantity of interest. We believe that exploiting this distinction will be particularly important in assessing the classical simulability of the experiments performed on increasingly large quantum computers.

\section*{Acknowledgments}
M.C. acknowledges support by the Laboratory Directed Research and Development (LDRD) program of Los Alamos National Laboratory (LANL) under project number 20260043DR. This work was also supported by the Quantum Science Center (QSC), a National Quantum Information Science Research Center of the U.S. Department of Energy (DOE); and by LANL's ASC Beyond Moore’s Law project.

\bibliography{quantum} 

\clearpage
\onecolumngrid
\appendix

\section{Moving frames and general correlation functions}
\label{app:frames}

The change of representation introduced in the main text can be applied to arbitrary sequences of forward and backward evolutions. Let $U_{b:a}=u_b\cdots u_{a+1}$ denote the evolution between steps $a$ and $b$. Defining $v_t=e^{-i\widetilde h_t}$ and $V_{b:a}=v_b\cdots v_{a+1}$, we have
\begin{equation}
    U_{b:a}=G_bV_{b:a}G_a^\dagger.
\end{equation}
An operator $Q$ inserted between two periods of evolution at step $t$ is therefore replaced by $\widetilde Q_t=G_t^\dagger QG_t$. The same transformation applies when the subsequent evolution is backwards in time. For instance,
\begin{equation}
    U_t^\dagger Q U_t
    =V_t^\dagger(G_t^\dagger QG_t)V_t.
\end{equation}
These identities allow us to express correlation functions involving operator insertions and repeated evolutions in terms of the transformed generators.

The formulation also extends directly to continuous-time dynamics. Writing $U(t)=G(t)V(t)$, the Hamiltonian generating $V(t)$ is
\begin{equation}
    \widetilde H(t)=G^\dagger(t)H(t)G(t)
    -iG^\dagger(t)\partial_tG(t).
\end{equation}
For a Hamiltonian $H(t)=H_0(t)+H_{\rm r}(t)$, one may absorb the dynamics generated by $H_0(t)$ into the frame by choosing $i\partial_tG(t)=H_0(t)G(t)$. The transformed Hamiltonian is then $\widetilde H(t)=G^\dagger(t)H_{\rm r}(t)G(t)$.

Finally, the transformed observables need not be supported exclusively on the core, nor does the initial state need to factorize between the core and bath. Consider a quantity of the form in Eq.~\eqref{eq:general_target}, expressed in the chosen representation, and write
\begin{align}
    K=\sum_a K_a^C\otimes K_a^B,\qquad
    L=\sum_b L_b^C\otimes L_b^B,\qquad
    O=\sum_\beta O_\beta^C\otimes O_\beta^B.
\end{align}
Then
\begin{equation}
    F=\sum_{a,b,\beta}
    \Tr_C[O_\beta^C K_a^C
    \sigma_{ab}^{(\beta)} L_b^{C\dagger}],
    \label{eq:general-influence}
\end{equation}
where
\begin{equation}
    \sigma_{ab}^{(\beta)}
    =\Tr_B[(\id_C\otimes O_\beta^B K_a^B)
    \rho_0(\id_C\otimes L_b^{B\dagger})].
\end{equation}
Thus, the influence of the bath depends not only on its dynamics but also on its correlations with the core in the initial state and on the bath operators appearing in the transformed measurements.

\section{Stochastic environments and folded evolution}
\label{app:records}

\subsection{Interference between bath histories}

Consider the stochastic construction introduced in Eq.~\eqref{eq:conditional-gate}. We work in the interaction picture of the internal bath dynamics and denote the resulting sequence of boundary gates by $e^{-ig_j A_j\otimes B_j}$, with $B_j^2=\id$. Expanding each boundary gate in terms of the projectors $P_j^\pm=(\id\pm B_j)/2$ gives an evolution of the form
\begin{equation}
    V=\sum_{\boldsymbol{s}}V_{\boldsymbol{s}}
    \otimes K_{\boldsymbol{s}},\qquad
    K_{\boldsymbol{s}}=P_m^{s_m}\cdots P_1^{s_1},
\end{equation}
where $\boldsymbol{s}=(s_1,\ldots,s_m)$ and $V_{\boldsymbol{s}}$ is the core evolution obtained by replacing the $j$th boundary gate by $e^{-ig_js_jA_j}$.

For a product initial state $\rho_C\otimes\rho_B$ and a readout supported on the core, the exact expectation value is
\begin{align}
    F=\sum_{\boldsymbol{s},\boldsymbol{s}'}\Tr[O_C V_{\boldsymbol{s}}\rho_C
    V_{\boldsymbol{s}'}^\dagger]\Tr[K_{\boldsymbol{s}}\rho_B
    K_{\boldsymbol{s}'}^\dagger].
    \label{eq:influence}
\end{align}
The second factor is a discrete influence functional~\cite{feynman2000theory,lerose2021influence}. Sequentially sampling the projectors according to their Born probabilities generates histories with probabilities
\begin{equation}
    p_{\boldsymbol{s}}=
    \Tr[K_{\boldsymbol{s}}\rho_B K_{\boldsymbol{s}}^\dagger].
\end{equation}
The stochastic prediction is thus obtained by retaining only the diagonal terms of Eq.~\eqref{eq:influence}. The neglected terms describe interference between different bath histories.

For correlated initial states, the same construction applies upon replacing $\rho_C\Tr[K_{\boldsymbol{s}}\rho_B K_{\boldsymbol{s}'}^\dagger]$ in Eq.~\eqref{eq:influence} by
\begin{equation}
    \sigma_{\boldsymbol{s},\boldsymbol{s}'}
    =\Tr_B[(\id_C\otimes K_{\boldsymbol{s}})\rho_0
    (\id_C\otimes K_{\boldsymbol{s}'}^\dagger)].
\end{equation}
In the stochastic approximation, one samples histories with probabilities $p_{\boldsymbol{s}}=\Tr[\sigma_{\boldsymbol{s},\boldsymbol{s}}]$ and initializes the core in the corresponding conditional state $\sigma_{\boldsymbol{s},\boldsymbol{s}}/p_{\boldsymbol{s}}$.

A useful exact limit arises when all the bath contact operators $B_j$ commute in the interaction picture of the internal bath dynamics. In this case, the $K_{\boldsymbol{s}}$ are mutually orthogonal projectors, and the off-diagonal contributions to Eq.~\eqref{eq:influence} vanish. The bath can therefore be represented exactly by a distribution of classical histories for measurements supported on the core. Any additional approximations to the bath dynamics must be accounted for separately.

\subsection{Shared histories for folded evolution}

For quantities involving repeated forward and backward evolutions, we sample a bath history $\boldsymbol{s}$ with probability $p_{\boldsymbol{s}}$ and use the corresponding conditional evolution $V_{\boldsymbol{s}}$ throughout the calculation. For instance, consider an echo operator $E=V^\dagger QV$, where $Q$ acts on the core. For a product initial state and a core operator $M$, we approximate
\begin{equation}
    \Tr[\rho_0 EME^\dagger]\approx
    \sum_{\boldsymbol{s}}p_{\boldsymbol{s}}
    \Tr[\rho_C E_{\boldsymbol{s}}M E_{\boldsymbol{s}}^\dagger],
\end{equation}
where
\begin{equation}
    E_{\boldsymbol{s}}=V_{\boldsymbol{s}}^\dagger QV_{\boldsymbol{s}}.
\end{equation}
Using the same bath history throughout the calculation preserves the cancellation between forward and backward evolutions when $Q=\id$. This property would generally be lost if independent histories were sampled for the different occurrences of $V$.

\section{Numerical implementation}
\label{app:numerics}

\subsection{Coherent core and matrix-product-state environment}

In the numerical illustration, the coherent core consists of a  contiguous region of $q$ qubits containing the perturbation and  measurement sites. The remaining qubits are partitioned into a left  and a right bath, each represented by a matrix product state with  maximum Schmidt rank $\chi$. The Schmidt ranks across the two  core--bath boundaries are also restricted to $\chi$.

For the calculations reported in Table~\ref{tab:ccs-convergence},  the core is represented by a single uncompressed tensor
\begin{equation}
    \Psi^{s_1\cdots s_q}_{\alpha\beta},
    \qquad s_k\in\{0,1\},
\end{equation}
where $\alpha$ and $\beta$ are the Schmidt indices connecting the  core to the left and right baths, respectively. The number of  coefficients required to represent the state therefore scales as
\begin{equation}
    O\left(2^q\chi^2+(n-q)\chi^2\right).
\end{equation}
For fixed $q$ and $\chi$, the storage of the state scales linearly  with the total system size. All gates in the evolution circuit  are applied, with truncations performed only within the baths and  across the core--bath boundaries.

To study the propagation of the perturbation over increasingly  large distances, as in Fig.~\ref{fig:ccs-response}, we consider
\begin{equation}
    j=\lfloor n/2\rfloor+1,\qquad
    i=\lfloor 3n/4\rfloor+1,
\end{equation}
and construct a core of size
\begin{equation}
    q=2\left\lceil\frac{i-j+3}{2}\right\rceil,
\end{equation}
starting at site $j-1$. To accommodate these larger cores, we factorize the core tensor into a matrix product state. Unlike the  bath, where compression is controlled by the maximum Schmidt 
rank $\chi$, within the core we retain the Schmidt coefficients  such that the relative discarded squared weight at each truncation does not exceed $\tau=10^{-8}$.

\subsection{Initial state and evolution circuit}

The initial state is a definite-parity ground-state representative of the Hamiltonian in Eq.~\eqref{eq:xy-hamiltonian}. Its tensor-network representation is constructed using a sequence of adjacent Majorana rotations, followed by compression and the construction of the coherent core. The free-fermion reference instead starts from the exact covariance matrix of the target initial state.

We define the gates
\begin{align}
    U_Z(s)=\prod_{k=1}^{n}e^{-i0.6sZ_k},\quad 
    U_{\rm e}(s)=
    \prod_{\substack{k=1\\k\,{\rm even}}}^{n-1}
    e^{-is(X_kX_{k+1}+0.5Y_kY_{k+1})},\quad
    U_{\rm o}(s)=
    \prod_{\substack{k=1\\k\,{\rm odd}}}^{n-1}
    e^{-is(X_kX_{k+1}+0.5Y_kY_{k+1})}.
\end{align}
A single step of the second-order product formula is given by
\begin{equation}
    u_{\delta t}=
    U_Z(\delta t/2)
    U_{\rm e}(\delta t/2)
    U_{\rm o}(\delta t)
    U_{\rm e}(\delta t/2)
    U_Z(\delta t/2),
\end{equation}
with $\delta t=0.05$. Gates within each layer are applied in ascending order of their site indices. The evolution at time $t=m\delta t$ is thus given by $U(t)=u_{\delta t}^{m}$.

The structural backward light cone of $Z_i$ is obtained by propagating its support backwards through the circuit, including each gate whose support intersects the current support of the observable. For the evolution times $T=0.16n$ considered in the main text, the resulting light cone encompasses the entire chain. 

\subsection{Free-fermion reference}

The Hamiltonian in Eq.~\eqref{eq:xy-hamiltonian} is quadratic in fermionic operators under the Jordan--Wigner transformation. Introducing the Majorana operators
\begin{equation}
    \gamma_{2k-1}=
    \left(\prod_{\ell=1}^{k-1}Z_\ell\right)X_k,
    \qquad
    \gamma_{2k}=
    \left(\prod_{\ell=1}^{k-1}Z_\ell\right)Y_k,
\end{equation}
both the elementary gates of the product-formula evolution and the perturbation $B_j$ are fermionic Gaussian unitaries. Moreover, the measured observable satisfies
\begin{equation}
    Z_i=-i\gamma_{2i-1}\gamma_{2i}.
\end{equation}
Thus, the response in Eq.~\eqref{eq:response} can be calculated exactly by propagating the Majorana covariance matrix.

Using the convention
\begin{equation}
    \Gamma_{ab}=-\frac{i}{2}\Tr[\rho[\gamma_a,\gamma_b]],
\end{equation}
a Gaussian unitary $U$ acts as $\Gamma\mapsto R\Gamma R^{\mathsf T}$, where $R$ is the orthogonal matrix defined by~\cite{goh2023lie}
\begin{equation}
    U^\dagger\gamma_a U=\sum_{b=1}^{2n}R_{ab}\gamma_b.
\end{equation}
Denoting by $R(t)$ and $R_{B_j}$ the orthogonal transformations associated with the evolution circuit and perturbation, respectively, the exact response is
\begin{equation}
    \Delta Z_i(t)=
    \left[
    R(t)\left(R_{B_j}\Gamma_0R_{B_j}^{\mathsf T}
    -\Gamma_0\right)R(t)^{\mathsf T}
    \right]_{2i-1,2i},
\end{equation}
where $\Gamma_0$ is the covariance matrix of the initial ground state. Since the free-fermion reference implements the same second-order product formula as the CCS calculation, the comparison does not include product-formula errors.

\subsection{Error metrics and comparison with shot noise}

The response is obtained from the difference between the expectation values computed for the perturbed and unperturbed branches. Each expectation value is normalized by the squared norm of its corresponding tensor-network state before taking the difference.

For a set of sampled times $\mathcal T$, the relative root-mean-square error reported in the main text is defined as
\begin{equation}
    \epsilon_{{\rm RMS},i}=
    \sqrt{
    \frac{\sum_{t\in\mathcal T}
    |\Delta Z_i^{\rm CCS}(t)-\Delta Z_i^{\rm exact}(t)|^2}
    {\sum_{t\in\mathcal T}
    |\Delta Z_i^{\rm exact}(t)|^2}
    }.
\end{equation}
This metric accounts for errors introduced both when encoding the initial ground state and when compressing the state during its subsequent evolution. We also compute the maximum absolute 
error
\begin{equation}
    \epsilon_{\max}=
    \max_{i\in\mathcal I,\,t\in\mathcal T}
    |\Delta Z_i^{\rm CCS}(t)-\Delta Z_i^{\rm exact}(t)|,
\end{equation}
where $\mathcal I=\{j+5,\lfloor 3n/4\rfloor+1\}$ contains the two measurement sites considered in the scaling study.

To compare the CCS errors with the statistical uncertainty associated with quantum measurements, let $z_{i,B}(t)$ and $z_{i,0}(t)$ denote the exact expectation values of $Z_i$ in the perturbed and unperturbed branches, respectively. Estimating each expectation value using $M$ independent ideal measurements gives a standard error in the response of
\begin{equation}
    \sigma_i(t)=
    \sqrt{\frac{
    2-z_{i,B}(t)^2-z_{i,0}(t)^2}{M}}.
\end{equation}
Taking $M=10^5$, the CCS calculations reported in the main text satisfy both $\epsilon_{\max}\leq 10^{-3}$ and
\begin{equation}
    \max_{i\in\mathcal I,\,t\in\mathcal T}
    \frac{|\Delta Z_i^{\rm CCS}(t)-
    \Delta Z_i^{\rm exact}(t)|}{\sigma_i(t)}
    \leq 0.25.
\end{equation}
The comparison is made with the pointwise statistical uncertainty of ideal quantum measurements.

\subsection{Computational resources}

The simulations reported in the main text are performed using double-precision arithmetic. For $n=80$, $90$, and $100$, the calculations with $\chi=32$ and internal truncation tolerance $\tau=10^{-8}$ take approximately $8.9$, $11.8$, and $15.5$ minutes, respectively, using two numerical threads. These times include the evolution of both the perturbed and unperturbed states but exclude the preparation of the initial tensor-network state and the calculation of the free-fermion reference.

\subsection{Comparison with conventional matrix-product-state evolution}
\label{app:mps-comparison}

For the Hamiltonian in Eq.~\eqref{eq:xy-hamiltonian}, we can also investigate to what extent preferentially retaining correlations along the path connecting the perturbation and measurement sites is useful as compared to conventional MPS evolution. For this purpose, we consider the same $n=50$, $i=j+5$, $T=8$ problem as in Table~\ref{tab:ccs-convergence}. We start from the same rank-16 site-MPS preparation of the ground state in all calculations and use the same finite evolution circuit and sampled times as in the main text. We compare calculations in which we retain at most $\chi$ Schmidt coefficients at every bond to calculations in which we impose a uniform tolerance $\tau$ on the relative discarded squared Schmidt weight. We also perform CCS calculations in which we use a rank cap $\chi$ in the bath and at the core--bath boundaries, and a tolerance of $10^{-8}$ within the core. Unlike in Table~\ref{tab:ccs-convergence}, here the cores are represented as MPSs even for the smaller values of $q$, so that we can perform all calculations using the same site-MPS evolution routine. 

For each choice of truncation criterion, we compress the common prepared state in a right-to-left Schmidt sweep using that criterion before applying the perturbation and evolving the two branches. We use complex128 arithmetic, apply each gate to a two-site tensor at the orthogonality center and split the tensor by singular value decomposition. The implementation was checked against a dense statevector evolution on six qubits. We report the total error relative to the exact free-fermion reference, thus also accounting for the approximation of the initial state.

\begin{table}[h]
    \centering
    \setlength{\tabcolsep}{5pt}
    \renewcommand{\arraystretch}{1.08}
    \begin{tabular}{lrrrrrrr}
        \toprule
        Truncation policy & $q$ & $\chi$ & $\tau$ & $\epsilon_{\rm RMS}$ (\%) & $\epsilon_{\max}$ & Coefficients & Time (s) \\
        \midrule
        Uniform rank & -- & 4 & -- & 88 & $1.44\times10^{-1}$ & 1{,}512 & 2.4 \\
        Uniform rank & -- & 8 & -- & 36.3 & $6.70\times10^{-2}$ & 5{,}800 & 3.7 \\
        Uniform rank & -- & 16 & -- & 1.05 & $2.13\times10^{-3}$ & 22{,}184 & 9.3 \\
        Uniform rank & -- & 20 & -- & 0.146 & $3.09\times10^{-4}$ & 33{,}960 & 19.8 \\
        Uniform rank & -- & 24 & -- & 0.0907 & $1.65\times10^{-4}$ & 48{,}296 & 20.8 \\
        Uniform rank & -- & 32 & -- & 0.0537 & $1.05\times10^{-4}$ & 84{,}648 & 45.3 \\
        \midrule
        Uniform tail & -- & -- & $10^{-5}$ & 24.6 & $3.70\times10^{-2}$ & 7{,}478 & 4.2 \\
        Uniform tail & -- & -- & $10^{-6}$ & 3.54 & $7.37\times10^{-3}$ & 17{,}208 & 5.5 \\
        Uniform tail & -- & -- & $10^{-7}$ & 0.903 & $1.34\times10^{-3}$ & 36{,}068 & 7.6 \\
        Uniform tail & -- & -- & $3\times10^{-8}$ & 0.449 & $8.98\times10^{-4}$ & 52{,}268 & 9.0 \\
        Uniform tail & -- & -- & $10^{-8}$ & 0.296 & $5.49\times10^{-4}$ & 68{,}596 & 15.2 \\
        \midrule
        CCS & 8 & 4 & $10^{-8}$ & 49.9 & $9.43\times10^{-2}$ & 7{,}720 & 3.5 \\
        CCS & 8 & 8 & $10^{-8}$ & 24.9 & $5.22\times10^{-2}$ & 18{,}712 & 5.4 \\
        CCS & 12 & 8 & $10^{-8}$ & 9.89 & $2.54\times10^{-2}$ & 35{,}120 & 7.1 \\
        Displaced core & 12 & 8 & $10^{-8}$ & 36.3 & $6.70\times10^{-2}$ & 10{,}820 & 4.8 \\
        CCS & 16 & 8 & $10^{-8}$ & 3.06 & $6.02\times10^{-3}$ & 37{,}914 & 10.5 \\
        CCS & 8 & 16 & $10^{-8}$ & 0.199 & $3.95\times10^{-4}$ & 37{,}280 & 12.4 \\
        CCS & 12 & 16 & $10^{-8}$ & 0.291 & $5.23\times10^{-4}$ & 42{,}668 & 12.0 \\
        CCS & 16 & 16 & $10^{-8}$ & 0.327 & $5.89\times10^{-4}$ & 48{,}640 & 14.7 \\
        \bottomrule
    \end{tabular}
    \caption{Comparison of MPS truncation criteria for the $50$-qubit response. The core intervals are those of Table~\ref{tab:ccs-convergence}, except for the displaced $q=12$ core, which begins at site $5$ in the one-based convention. For the CCS rows the tolerance $\tau$ applies only to bonds within the core. The coefficient count is the largest number of complex coefficients stored in the MPS across the two sequential branch calculations. The time includes the compression of the common prepared state, evolution and readouts for both branches. Each calculation uses one numerical thread and is timed once on the same machine. }
    \label{tab:mps-comparison}
\end{table}

The results in Table~\ref{tab:mps-comparison} illustrate the importance of the choice of coherent core. For $\chi=8$, retaining additional correlations within a $12$-qubit core away from the perturbation and measurement sites leaves the error essentially unchanged with respect to uniform rank-capped MPS evolution. Instead, placing the core along the path connecting the two sites reduces the relative RMS error from $36.3\%$ to $9.89\%$. Furthermore, with a core of only eight qubits and $\chi=16$, we obtain a smaller error than conventional MPS evolution with a uniform tolerance of $10^{-8}$, while storing approximately half as many coefficients. We note that we have deliberately chosen a model for which conventional MPS methods perform well and for which we have access to the exact response. In our companion paper~\cite{bermejo2026otoc}, we demonstrate the computational advantages of CCS in a regime where conventional tensor-network methods struggle to reproduce the quantities of interest.

\section{Relation to other simulation methods}
\label{app:related}

Given the generality of CCS, it is perhaps not surprising that many existing approaches to the classical simulation of quantum systems can be understood as particular realizations of our framework, or provide techniques that can be employed at different stages of a CCS calculation. Indeed, one of the appealing features of CCS is that it allows us to combine ideas developed in the context of seemingly different simulation methods. Here we discuss how some of these methods fit within the framework presented in the main text.

The idea of retaining the quantum dynamics of a subsystem while approximating the influence of its surroundings is at the heart of several successful approaches to quantum many-body physics. In particular, quantum embedding methods, such as dynamical mean-field theory and density matrix embedding theory~\cite{georges1996dynamical,kotliar2001cellular,knizia2012density,kretchmer2018real}, provide natural prescriptions for constructing an effective environment for the coherent core. Similarly, the cluster mean-field and cluster phase-space methods in Refs.~\cite{starkov2018hybrid,starkov2020free,wurtz2018cluster,braemer2024cluster,nagao2025two} can be understood within CCS as particular choices of coherent subsystems and approximations to their surroundings in terms of effective fields and stochastic trajectories. Within CCS, one can employ these approximations after choosing a representation of the dynamics and identifying the degrees of freedom relevant to the quantity of interest. Moreover, different regions of the environment need not be treated using the same approximation.

Tensor-network methods offer considerable flexibility in representing both the coherent core and its environment. The MPS construction used in our numerical illustration is perhaps one of the simplest ways of combining CCS with tensor-network methods, whereby we choose the bonds across which correlations are to be retained to higher accuracy according to the physical quantity of interest. More generally, one can benefit from the extensive developments in tensor-network representations and contraction schemes, including those specifically designed to compute physical quantities without accurately representing the entire quantum state~\cite{markov2008simulating,white2018quantum,rakovszky2022dissipation,banuls2009matrix,carignano2024temporal}. These techniques can be employed both to reduce the cost of simulating the dynamics within the core and to describe the influence of the environment.

Another natural way of accounting for the influence of the environment is through influence-functional methods~\cite{feynman2000theory,strathearn2018efficient,jorgensen2019exploiting,lerose2021influence,vilkoviskiy2026temporal}. Indeed, the history expansion in Appendix~\ref{app:records} provides a starting point for introducing approximations to the influence of the bath on the core. One can thus exploit existing techniques for compressing influence functionals, as well as for constructing effective classical noise models from quantum environments~\cite{witzel2014converting}. Interestingly, within CCS one has the additional freedom of deciding which environmental degrees of freedom to integrate out, which to retain coherently, and which to account for through stochastic fields. This allows one to combine quantum and classical descriptions of the environment within the same calculation.

Pauli propagation and Lie-algebraic simulation methods~\cite{rall2019simulation,angrisani2024classically,rudolph2025pauli,somma2006efficient,goh2023lie,anschuetz2022efficient} can also be incorporated into CCS in several ways. In particular, identifying algebraic structures that admit efficient classical descriptions can guide our choice of representation of the dynamics. This is particularly appealing when a substantial part of the dynamics can be treated efficiently on the entire system, such that the coherent core can be constructed according to the correlations generated by the remaining interactions. Furthermore, one can employ Pauli propagation and Lie-algebraic techniques to simulate the dynamics within the core or its environment whenever their respective structures permit it. Thus, neither the coherent core nor its environment need be simulated in a statevector representation.

Finally, the idea of improving a calculation by progressively accounting for additional quantum correlations is shared by local interference algorithms~\cite{suchsland2026local} and cluster-correlation expansions for spin-bath decoherence~\cite{yang2008publisher,yang2009quantum}. While the former organize corrections in terms of clusters of gates and the latter employ a multiplicative expansion over clusters of bath degrees of freedom, the construction in Eq.~\eqref{eq:mobius} combines calculations on different coherent subsystems. An appealing aspect of this construction is that the individual calculations can themselves employ any of the techniques discussed above. One can thus envision combining CCS with expansions in clusters of gates, as well as employing different descriptions of the environment when calculating the contributions from different coherent subsystems.

\end{document}